\documentclass[aps,prb,reprint,twocolumn,nofootinbib,showpacs,floatfix]{revtex4-2}
\usepackage{amsmath,amssymb,amsfonts}
\usepackage{bm}
\usepackage{dsfont}
\usepackage{graphicx}
\usepackage{placeins}
\usepackage[colorlinks=true,linkcolor=blue,citecolor=blue,urlcolor=blue]{hyperref}
\usepackage{xcolor}

\newcommand{\dds}{\bm{\delta}}

\begin{document}

\title{Strain-tuned topological phase transitions in a magnetic Kane--Mele--Haldane ferromagnet: from quantum spin Hall to a higher-Chern quantum anomalous Hall phase}

\author{Masoud~Javan}
\affiliation{Department of Physics, Faculty of Sciences, Golestan University, Gorgan, Iran}

\date{\today}

\begin{abstract}
Elastic strain is a contact-free control knob for quantum materials, but its use in magnetically driven topological phases remains largely unexplored. We show that uniaxial strain acting on a magnetic Kane--Mele--Haldane--Rashba ferromagnet on the honeycomb lattice drives a complete sequence of topological phase transitions at fixed magnetization. The strain displaces the Dirac points, renormalizes their Berry-curvature mass by a factor $g(\eta)=(2\eta+1)\sqrt{4\eta^2-1}/(3\sqrt{3}\eta^2)$, and finally annihilates them in a quadratic band touching at $\eta=1/2$. Analytically, the quantum spin Hall (QSH) to quantum anomalous Hall (QAH) transition line is $M_c(\eta)=3\sqrt{3}\lambda_{\rm SO}g(\eta)$ for vanishing Rashba coupling; at finite Rashba coupling the gap closes at the two valleys---an inversion-related pair---while the remainder of the exchange-induced crossing contour is gapped by the Rashba mixing, leaving a bulk gap of order $\lambda_R$. Each valley closing is of Dirac type and transfers one unit of Chern number; because the inversion symmetry that survives the out-of-plane exchange preserves the orientation of momentum space, the two closings transfer with the same sign, producing a higher-Chern QAH phase with $C=-2\,\mathrm{sgn}(M)$ and two co-propagating chiral edge channels. All Chern numbers are verified by mesh-converged lattice (Fukui--Hatsugai--Suzuki) calculations and by an independent Kubo-formula Berry-curvature integration, and the Rashba-induced shift of the transition line is quantified and traced to a second-order valley level repulsion. Where the Haldane term breaks time-reversal symmetry, the phases are classified by the spin Chern number (exact at $\lambda_R=0$) rather than by a $\mathbb{Z}_2$ index. A quadratic-band-touching point at $\eta=1/2$ is shown to preserve the spin-Chern parity while reshaping the Chern landscape. Anderson-disorder calculations of spectral flow and the density of states establish the robustness window of the strain-tuned QAH phase. Our results establish elastic strain as a quantitative handle on magnetic Chern insulators on the honeycomb lattice.
\end{abstract}


\maketitle

\section{Introduction}

The quantum anomalous Hall (QAH) effect---a quantized Hall conductance $\sigma_{xy}=Ce^2/h$ at zero magnetic field---realizes the long-sought dissipationless chiral transport of Chern insulators in magnetically ordered systems \cite{Haldane1988,Yu2010,Chang2013}. Following its prediction in magnetically doped topological-insulator thin films \cite{Yu2010}, its observation in Cr-doped $(\mathrm{Bi},\mathrm{Sb})_2\mathrm{Te}_3$ \cite{Chang2013}, and its consolidation in the intrinsic antiferromagnetic topological insulator MnBi$_2$Te$_4$ and its superlattices \cite{Otrokov2019,Deng2020}, attention has shifted from proving the effect to controlling it: gate tuning, thickness control, and heterostructuring are now routinely used to steer systems between Chern numbers and to stabilize the quantized regime \cite{Qi2011,Hasan2010}.

On the theory side, the minimal model ingredients of the QAH effect on the honeycomb lattice were identified early: Haldane's complex next-nearest-neighbor hopping \cite{Haldane1988}, the Kane--Mele intrinsic spin--orbit coupling that generates the quantum spin Hall (QSH) state \cite{KaneMele2005a,KaneMele2005b}, an out-of-plane exchange field \cite{Semenoff1984}, and the Rashba coupling that converts spin-conserved band crossings into topologically active avoided crossings \cite{Qiao2010}. In this framework the exchange field competes with the spin--orbit mass and drives a QSH$\to$QAH transition; the Rashba coupling, although it breaks spin conservation, is essential for opening a gap along the exchange-induced crossing contour and thereby rendering the transition sharp.

What has remained largely unexplored in this setting is \emph{elastic strain}. Strain is a reversible, non-invasive, and in graphene-family materials a remarkably strong control parameter: uniaxial strain renormalizes the nearest-neighbor hoppings anisotropically, shifts the Dirac points, and at a critical strain merges and annihilates them at a quadratic band touching (QBT) \cite{Pereira2009,Guinea2010}. Strain-induced pseudomagnetic fields and strain-driven gap engineering have been studied extensively in graphene \cite{Guinea2010}, but the \emph{combined} action of strain and magnetism on the topological indices of the honeycomb QAH platform has not been mapped. In particular, three questions arise naturally: (i) how does the QSH$\to$QAH transition line $M_c$ move under strain?; (ii) does the Dirac-point merging destroy the topological phases or merely reorganize them?; (iii) how robust is the resulting QAH phase against disorder?

Here we answer these questions for the magnetic Kane--Mele--Haldane--Rashba model. Our main results are as follows.
\begin{enumerate}
\item We derive analytically the strain-dependent Dirac points $K(\eta)$ and the strain renormalization $g(\eta)$ of the topological mass, $g(\eta)=(2\eta+1)\sqrt{4\eta^2-1}/(3\sqrt{3}\eta^2)$, and verify them numerically.
\item We obtain the exact QSH$\to$QAH phase boundary $M_c(\eta)=3\sqrt{3}\lambda_{\rm SO}\,g(\eta)$ for $\lambda_R\to 0$, in closed form for arbitrary strain, and validate it against numerical Chern numbers computed with the Fukui--Hatsugai--Suzuki (FHS) method \cite{Fukui2005} and against the direct monitoring of the valley gap closings.
\item We show that at finite Rashba coupling the system remains gapless on the crossing contour only at the two valleys, which form an inversion-related pair; the rest of the contour is gapped by the Rashba mixing. Each valley closing transfers one unit of Chern number and, because inversion preserves the orientation of momentum space, the pair transfers with the same sign. The resulting phase for $M_c^{\rm num}(\lambda_R)<|M|$ is a \emph{higher-Chern QAH phase} with $C=-2\,\mathrm{sgn}(M)$, carrying two co-propagating chiral edge modes per edge. We quantify the Rashba-induced downward shift of the boundary, $M_c^{\rm num}(\lambda_R)$, and chart the full $(M,\eta)$ phase diagram including the strain-collapsed gapless regions.
\item We demonstrate by spin-Chern diagnostics that the $C=0$ phase survives the Dirac-point merging at $\eta=1/2$ with its spin-Chern parity intact, and we establish the disorder robustness of the C\,$=\,\pm2$ phase by Anderson-disordered ribbon spectral flow and density-of-states calculations.
\end{enumerate}

The paper is organized as follows. Section~\ref{sec:model} defines the model and its symmetries. Section~\ref{sec:dirac} derives the strained Dirac structure and the mass factor $g(\eta)$. Section~\ref{sec:phase} presents the topological phase diagram and the analytic transition lines. Sections~\ref{sec:edges} and~\ref{sec:berry} discuss band structures, edge states, and the Berry-curvature redistribution. Section~\ref{sec:disorder} addresses disorder robustness, and Section~\ref{sec:conc} concludes. Appendix~\ref{sec:methods} documents the numerical methods and the verification of every topological assignment.

\section{Model}\label{sec:model}

We consider a spinful honeycomb lattice at half filling, with nearest-neighbor (NN) bonds $\dds_1$ and $\dds_{2,3}$ carrying hoppings $t_1$ and $t_2=\eta t_1$, respectively (uniaxial strain along $\dds_1$; the lattice constant is set to 1). The Bloch Hamiltonian in the basis $(A{\uparrow},A{\downarrow},B{\uparrow},B{\downarrow})$ reads
\begin{equation}\label{eq:H}
H(\bm{k})=H_{\rm NN}+H_{\rm KM}+H_{\rm Hal}+H_R+M s_z,
\end{equation}
with
\begin{subequations}
\begin{align}
H_{\rm NN}(\bm{k})&=\begin{pmatrix}0&f(\bm{k})\\ f^*(\bm{k})&0\end{pmatrix}\otimes \mathds{1}_2,\label{eq:HNN}\\
f(\bm{k})&=t_1e^{i\bm{k}\cdot\dds_1}+\eta t_1\left(e^{i\bm{k}\cdot\dds_2}+e^{i\bm{k}\cdot\dds_3}\right),\\
H_{\rm KM}(\bm{k})&=m_{\rm KM}(\bm{k})\,\tau_z s_z,\qquad
H_{\rm Hal}(\bm{k})=m_{\rm H}(\bm{k})\,\tau_z,\\
m_{\rm KM}(\bm{k})&=\lambda_{\rm SO}\,m(\bm{k}),\qquad
m_{\rm H}(\bm{k})=\lambda_{\rm H}\,m(\bm{k}),\\
m(\bm{k})&=-2\sum_{i=1}^{3}\nu_i\sin(\bm{k}\cdot\bm{d}_i),\label{eq:mass}\\
H_R(\bm{k})&=\begin{pmatrix}0&g_R(\bm{k})\\ g_R^\dagger(\bm{k})&0\end{pmatrix},\label{eq:HR}
\end{align}
\end{subequations}
where $\tau_z$ acts on the sublattice, $s_z$ on the spin, $\bm{d}_i=\dds_j-\dds_k$ (cyclic) are the next-nearest-neighbor (NNN) vectors, and $g_R(\bm{k})=i\lambda_R\sum_{i}(\dds_{iy}s_x-\dds_{ix}s_y)e^{i\bm{k}\cdot\dds_i}$. The exchange field $M s_z$ represents a ferromagnetic out-of-plane order, $\lambda_{\rm SO}$ the intrinsic spin--orbit coupling generated by curvature or proximity \cite{KaneMele2005a,Qiao2010}, and $\lambda_{\rm H}$ a spin-independent Haldane term arising, e.g., from a chiral spin texture of the NNN exchange \cite{Haldane1988,Ohgushi2000}.

Throughout we use the circulation pattern $\nu_i=-1$ for the cyclic choice $\bm{d}_1=\dds_2-\dds_3$, $\bm{d}_2=\dds_3-\dds_1$, $\bm{d}_3=\dds_1-\dds_2$; all Chern numbers below are quoted in this convention, in which the unstrained spin-up Kane--Mele copy carries $C_\uparrow=-1$. We use $\lambda_{\rm SO}=0.10\,t_1$, $\lambda_{\rm H}=0.08\,t_1$, and $\lambda_R=0.02\,t_1$ unless stated otherwise. The hierarchy $\lambda_{\rm H}<\lambda_{\rm SO}$ places the unstrained $M=0$ system in the QSH phase; the complementary regime $\lambda_{\rm H}>\lambda_{\rm SO}$ realizes a two-copy Haldane Chern insulator at $M=0$ and is analyzed in Sec.~\ref{sec:phase}.

\emph{Symmetries.} At $\lambda_R=0$ the model conserves $s_z$, which provides the spin-Chern classification used below. Time-reversal symmetry requires both $M=0$ \emph{and} $\lambda_{\rm H}=0$: the Haldane term $i\lambda_{\rm H}\nu_i$ is odd under $\mathcal{T}$ (unlike the Kane--Mele term, which is even because $s_z$ flips while $i\to-i$). With the baseline $\lambda_{\rm H}\neq0$ the $\mathbb{Z}_2$ index is therefore not defined anywhere in the phase diagram; the $C=0$ phases are instead characterized by the spin Chern number at $\lambda_R=0$, and reduce to the genuine $\mathbb{Z}_2$-classified QSH state in the Kane--Mele limit $\lambda_{\rm H}\to0$. The Rashba term breaks $s_z$ conservation. The vertical mirrors are broken by the out-of-plane exchange $M s_z$ (spin is an axial vector and flips under a reflection), but the two-dimensional inversion ($C_{2z}$, $\bm{k}\to-\bm{k}$, implemented by a sublattice swap and a $\pi$ spin rotation about $z$) is preserved for \emph{all} parameters. Inversion is the symmetry that underlies the doubled Chern number of Sec.~\ref{sec:phase}. All real-space constructions (ribbons, clusters, disorder) are validated against the Bloch Hamiltonian to a relative spectral accuracy of $10^{-14}$, and all Chern numbers are cross-checked between the Fukui--Hatsugai--Suzuki (FHS) method\cite{Fukui2005} and a direct Berry-curvature integration, agreeing within the discretization error (Appendix~\ref{sec:methods}).

\section{Strain-engineered Dirac points and the mass factor}\label{sec:dirac}

The strain enters the topological structure through two channels: it displaces the Dirac points and it renormalizes the NNN mass they carry. Solving $f(\bm{k})=0$ for $\eta\ge 1/2$ yields the Dirac pair (mod reciprocal-lattice vectors)
\begin{equation}\label{eq:Keta}
\bm{K}(\eta)=\left(0,\ \pm\frac{2}{\sqrt{3}}\arccos\frac{-1}{2\eta}\right),
\end{equation}
which approaches $\bm{K}(\eta\!=\!1)=(0,\pm 2.418)$ and collapses at $\eta=1/2$ onto a quadratic band touching. At $\eta=1$ the two solutions of $|f(\bm{k})|=0$ on the BZ boundary are symmetry-related images of the two inequivalent valleys; for $\eta\neq1$ both branches are captured by Eq.~\eqref{eq:Keta} up to reciprocal-lattice translations.

The NNN mass function in Eq.~\eqref{eq:mass} evaluated at $\bm{K}(\eta)$ gives the topological Dirac mass. Writing $m(\bm{K}(\eta))=\mp 3\sqrt{3}\,g(\eta)$ for the two valleys, one finds
\begin{equation}\label{eq:geta}
g(\eta)=\frac{(2\eta+1)\sqrt{4\eta^2-1}}{3\sqrt{3}\,\eta^{2}},
\end{equation}
with $g(1)=1$, $g(\eta\to1/2^+)\to0$, and $g(\eta)$ slowly varying ($g(0.8)=0.977$, $g(1.3)=0.984$). Equation~\eqref{eq:geta} is derived in Appendix~\ref{app:derivation}. The effective Dirac Hamiltonian at valley $\tau=\pm$ for spin $s=\pm$ is
\begin{equation}\label{eq:masses}
h_{s\tau}(\bm{q})=sM\,\mathds{1}+v_\tau(\eta)(\tau q_x\sigma_x+q_y\sigma_y)+m_{s\tau}\sigma_z,
\end{equation}
with $m_{s\tau}=\tau\,3\sqrt{3}(\lambda_{\rm H}+s\lambda_{\rm SO})\,g(\eta)$ and $v_\tau(\eta)$ the strain-renormalized Dirac velocity. The exchange field acts as a spin-dependent \emph{shift} of the Dirac cones rather than as a Dirac mass; this distinction from BHZ-type thin-film models\cite{Yu2010,Liu2010} shapes the entire phase diagram below.

\section{Topological phase diagram}\label{sec:phase}

\begin{figure*}[t]
\includegraphics[width=\textwidth]{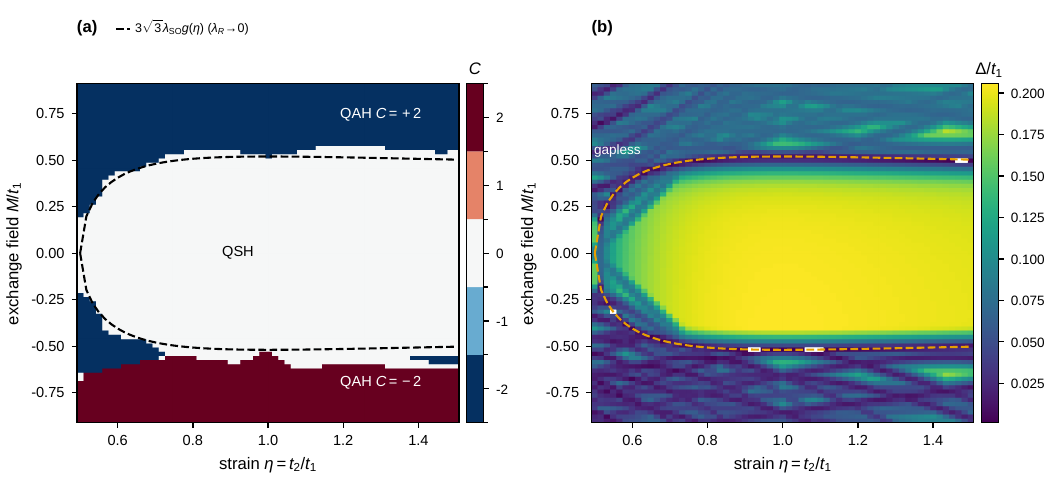}
\caption{(a) Chern number $C$ of the occupied bands in the (exchange field, strain) plane at $\lambda_{\rm SO}=0.1$, $\lambda_{\rm H}=0.08$, $\lambda_R=0.02$ (Fukui--Hatsugai--Suzuki, $18\times18$ mesh). The dashed line is the analytic boundary $M_c(\eta)=\pm3\sqrt{3}\lambda_{\rm SO}g(\eta)$ derived for $\lambda_R\to0$. QSH: the $C=0$ phase (spin-Chern insulator at $\lambda_R=0$); QAH: higher-Chern quantum anomalous Hall phases with $C=\mp2$. In the gapless column around $\eta=1/2$ (and in the narrow stripe hugging the transition line, where the direct gap falls below the mesh resolution) the Chern number is undefined; the scattered values visible there are mesh artifacts of the gapless system. (b) Corresponding bulk gap $\Delta$ (minimum direct gap at half filling, evaluated on a grid that includes the strained valleys); gapless regions surround the QBT column $\eta=1/2$ and the transition line.}
\label{fig:phasediagram}
\end{figure*}

We classify the phases by the Chern number $C$ of the two occupied bands (FHS on an $18\times18$ $\bm{k}$ mesh; Appendix~\ref{sec:methods}), by the spin Chern number $C_s=(C_\uparrow-C_\downarrow)/2$ at $\lambda_R=0$ where $s_z$ is conserved, and---at $\lambda_{\rm H}=0$, $M=0$, where time-reversal symmetry is intact---by the $\mathbb{Z}_2$ index $\nu$. Figure~\ref{fig:phasediagram} shows the resulting $(M,\eta)$ phase diagram.

\subsection{Analytic transition line}

For $\lambda_R=0$ the spin sectors decouple, $H(\bm{k})=H_\uparrow\oplus H_\downarrow$, with spin-$s$ bands $E_{s\pm}(\bm{k})=sM\pm\sqrt{|f(\bm{k})|^2+m_s(\bm{k})^2}$ and $m_s(\bm{k})=(\lambda_{\rm H}+s\lambda_{\rm SO})m(\bm{k})$. Writing $A(\bm{k})=\sqrt{|f|^2+m_\uparrow^2}$ and $B(\bm{k})=\sqrt{|f|^2+m_\downarrow^2}$, the two bands adjacent to the Fermi level are the spin-up valence band $E_{\uparrow -}=M-A$ and the spin-down conduction band $E_{\downarrow +}=-M+B$. Their separation,
\begin{equation}
E_{\downarrow +}(\bm{k})-E_{\uparrow -}(\bm{k})=-2M+A(\bm{k})+B(\bm{k}),
\end{equation}
is smallest where $A+B$ is smallest, i.e., at the valleys, where $A+B=m_\uparrow+m_\downarrow$ with $m_{\uparrow,\downarrow}=3\sqrt{3}(\lambda_{\rm SO}\pm\lambda_{\rm H})g(\eta)$. The closing condition $2M=|m_\uparrow(\bm{K})|+|m_\downarrow(\bm{K})|$ therefore evaluates to
\begin{equation}\label{eq:Mc}
M_c(\eta)=3\sqrt{3}\,\lambda_{\rm SO}\,g(\eta),
\end{equation}
independently of $\lambda_{\rm H}$: the two spin masses at the valley are $3\sqrt{3}(\lambda_{\rm SO}\pm\lambda_{\rm H})g(\eta)$ and their sum is $2\cdot3\sqrt{3}\lambda_{\rm SO}g(\eta)$. Equation~\eqref{eq:Mc} is the exact $\lambda_R\to0$ phase boundary, valid for arbitrary strain $\eta\ge1/2$, and reduces to the known $M_c=3\sqrt{3}\lambda_{\rm SO}$ of the unstrained Kane--Mele--Rashba problem\cite{Qiao2010} at $\eta=1$. We have verified Eq.~\eqref{eq:Mc} by monitoring the valley direct gap itself: at $\eta=1$ it closes linearly in $|M-M_c|$ precisely at $M=0.5196$ for $\lambda_R=0$.

\begin{figure}[htbp]
\includegraphics[width=\columnwidth]{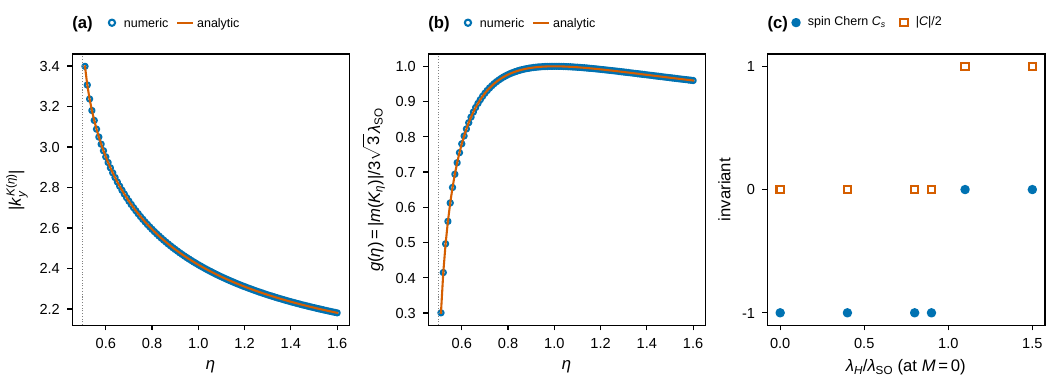}
\caption{(a) Numerically determined Dirac-point positions versus the analytic formula; the valleys merge at $\eta=1/2$. (b) Strain mass factor $g(\eta)$: numerics (circles) versus the analytic expression Eq.~\eqref{eq:geta} (line). (c) Spin Chern number $C_s$ at $\lambda_R=0$ (filled circles) and $|C|/2$ (open squares) at $M=0$ versus $\lambda_{\rm H}/\lambda_{\rm SO}$: QSH phase ($C_s=-1$, $C=0$) for $\lambda_{\rm H}<\lambda_{\rm SO}$---a genuine $\mathbb{Z}_2$ QSH insulator with $\nu=1$ at $\lambda_{\rm H}=0$---and two-copy Haldane QAH ($C_s=0$, $|C|=2$) for $\lambda_{\rm H}>\lambda_{\rm SO}$.}
\label{fig:merging}
\end{figure}

For $M>M_c$ at $\lambda_R=0$ the two bands cross on the entire contour $\{\bm{k}:A(\bm{k})+B(\bm{k})=2M\}$, which touches the valleys at $M=M_c$ and expands outward for larger $M$; the $\lambda_R=0$ system beyond $M_c$ is thus a gapless (band-overlap) semimetal with no well-defined Chern number, and FHS values quoted in that region are gauge- and mesh-dependent artifacts. The strain dependence of the valleys and of $g(\eta)$ is verified numerically in Fig.~\ref{fig:merging}(a) and~(b).

\subsection{Higher-Chern QAH phases}

At finite $\lambda_R$ the crossing contour is gapped by the Rashba mixing everywhere except at the valleys, where the two crossing states live on the same sublattice and are exactly decoupled from each other by the sublattice-off-diagonal Rashba term; the gap closing is thereby localized at the two valleys, which are exchanged by the inversion symmetry $C_{2z}$ that survives the out-of-plane exchange. Away from the valleys the magnitude of the contour anticrossing, $\Delta_{\rm cont}=2|\langle u_2|H_R|u_3\rangle|$, sets the bulk gap of the insulator (e.g. $\Delta_{\rm cont}\approx3.4\lambda_R$ at $(M,\eta)=(0.65,1)$; Sec.~\ref{sec:disorder}). The valley direct gap closes linearly, $\Delta_{\rm valley}\simeq 1.8\,|M-M_c^{\rm num}|$, at
\begin{equation}\label{eq:Mcnum}
\begin{aligned}
M_c^{\rm num}(\lambda_R)={}&0.5195,\ 0.5190,\ 0.5175,\ 0.5145,\\
&0.5110,\ 0.5000,\ 0.4655
\end{aligned}
\end{equation}
for $\lambda_R/t_1=0,\ 0.005,\ 0.01,\ 0.015,\ 0.02,\ 0.03,\ 0.05$ (at $\eta=1$): the Rashba coupling shifts the boundary downward. The shift is quantitatively accounted for by second-order level repulsion: at $M\approx M_c$ the valley hosts a near-degenerate triplet, and the crossing state that couples to the opposite-spin valley level $\Delta E\approx0.21\,t_1$ below it (Rashba matrix element $3\lambda_R$, fixed by the valley form factors) is repelled upward by $(3\lambda_R)^2/\Delta E$, displacing the closing to
$M_c^{\rm num}(\lambda_R)\simeq M_c-9\lambda_R^2/(2\Delta E)$, which reproduces the values of Eq.~\eqref{eq:Mcnum} to better than $0.001\,t_1$ for $\lambda_R\le0.02$ (Appendix~\ref{sec:methods}). At $\lambda_R=0.02$ the strained boundary follows the same $g(\eta)$ scaling: $M_c^{\rm num}(\eta=0.7)=0.471=0.922\,M_c^{\rm num}(\eta=1)$, in agreement with $g(0.7)=0.923$.

Each valley closing is a Dirac-type touching of the two bands adjacent to the Fermi level and transfers exactly one unit of Chern number. Because $C_{2z}$ preserves the orientation of momentum space, the two closings of an inversion-related pair transfer with the same sign, and the total jump is $\Delta C=-2\,\mathrm{sgn}(M)$. For $M_c^{\rm num}(\lambda_R)<|M|$ the system is therefore a gapped insulator with
\begin{equation}
C=-2\,\mathrm{sgn}(M),
\end{equation}
carrying Hall conductance $\sigma_{xy}=\mp 2e^2/h$ and two co-propagating chiral edge channels per edge. The $C=\pm2$ assignments follow from the FHS lattice Chern number, the Kubo-formula Berry-curvature integral, and the ribbon edge-state count, which agree on every gapped point (Appendix~\ref{sec:methods}). Beyond the window plotted in Fig.~\ref{fig:phasediagram} the higher-Chern phase persists up to $|M|\simeq2.6$ (at $\eta=1$); it remains gapped throughout, but the global gap---set by the Rashba anticrossing on the crossing contour, which approaches $\Gamma$ and its vanishing Rashba form factor---falls to $\approx0.009\,t_1\approx0.4\lambda_R$ at $|M|=2.6$. At still larger $|M|\approx3$ the direct gap closes again and $C$ returns to zero, consistent with the large-$M$ limit in which the occupied subspace reduces to the full majority-spin sector and carries no Chern number. Within the experimentally relevant window of Fig.~\ref{fig:phasediagram} no further transition occurs.

\subsection{QSH phase and the $\lambda_{\rm H}/\lambda_{\rm SO}$ hierarchy}

\begin{figure}[htbp]
\includegraphics[width=\columnwidth]{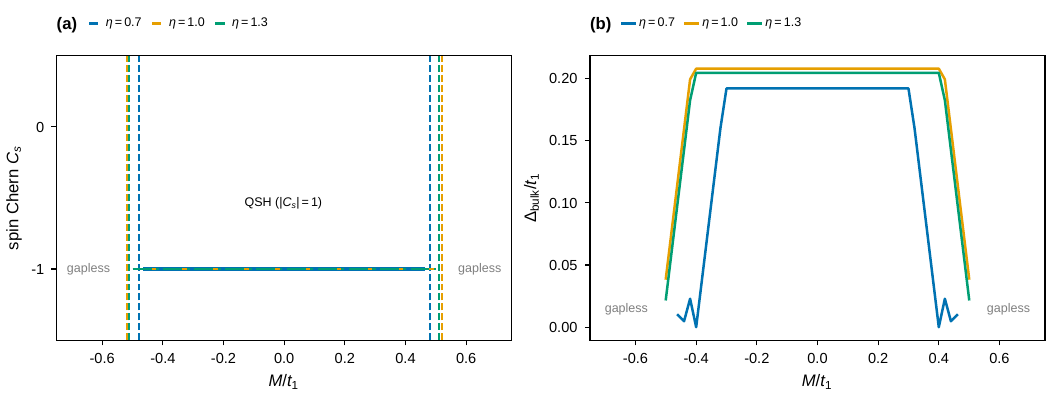}
\caption{Spin-Chern cuts at $\lambda_R=0$ for $\eta=0.7$, $1.0$, and $1.3$: (a) $C_s(\eta)$ versus $M$; the QSH regions $|C_s|=1$ end at $\pm M_c(\eta)=\pm3\sqrt{3}\lambda_{\rm SO}g(\eta)$ (dashed), beyond which the $\lambda_R=0$ system is a gapless semimetal. (b) The corresponding bulk gaps.}
\label{fig:cuts}
\end{figure}

For $\lambda_{\rm H}<\lambda_{\rm SO}$ the $M=0$ system has $C_\uparrow=-C_\downarrow=\mp1$ at $\lambda_R=0$: it is the adiabatic continuation of the Kane--Mele QSH state. At $\lambda_{\rm H}=0$ this identification is exact, time-reversal symmetry is intact, and the spin-Chern parity $|C_s|\bmod2$ equals the $\mathbb{Z}_2$ index $\nu=1$; for $\lambda_{\rm H}\neq0$ the Haldane term breaks $\mathcal{T}$ and the phase is characterized by its spin Chern number, which remains quantized at $\lambda_R=0$. The bulk gap $\Delta(0)=2\cdot3\sqrt{3}|\lambda_{\rm SO}-\lambda_{\rm H}|g(\eta)$ is set by the smaller of the two spin masses. For $\lambda_{\rm H}>\lambda_{\rm SO}$ both spin sectors carry the same Haldane mass and the $M=0$ system is a two-copy Haldane Chern insulator, $C=\mp2$ ($C_s=0$), with gap $2\cdot3\sqrt{3}(\lambda_{\rm H}-\lambda_{\rm SO})g(\eta)$. Figure~\ref{fig:merging}(c) shows the spin Chern number and $|C|/2$ versus $\lambda_{\rm H}/\lambda_{\rm SO}$ at $M=0$: the transition between the two regimes occurs exactly at $\lambda_{\rm H}=\lambda_{\rm SO}$. Within the QSH region at $M\neq0$ the spin-Chern cuts in Fig.~\ref{fig:cuts} show $C_s=\mp1$ throughout $|M|<M_c(\eta)$ at $\lambda_R=0$.

\subsection{Dirac-point merging: QSH survives, QAH collapses}

At $\eta\to1/2$ the two valleys merge into a QBT and $g(\eta)\to0$: the Dirac masses vanish and the exchange-shifted cones overlap, rendering the half-filled system gapless for all $M\neq0$ [Fig.~\ref{fig:phasediagram}(b)]. For $M=0$, however, the QSH phase \emph{survives} the merging: at $\lambda_R=0$ the spin Chern changes sign, $C_s=-1\to+1$, because the two valleys' mass structures pass through zero together for both spins, changing each spin's Chern number by $\pm2$ while $C_\uparrow+C_\downarrow=0$ is preserved and the parity $|C_s|\bmod2$---the quantity that reduces to the $\mathbb{Z}_2$ index at $\lambda_{\rm H}=0$---is untouched. The anisotropic side $\eta<1/2$ is therefore again the same spin-Chern (QSH) phase, with the roles of the two time-reversed copies exchanged. This is the Chern-transfer mechanism through a QBT: the QSH phase is protected across the merging, whereas the finite-$M$ QAH and the gapless regions collapse into the strain-collapsed column.

\section{Band structures and edge states}\label{sec:edges}

\begin{figure}[htbp]
\includegraphics[width=\columnwidth]{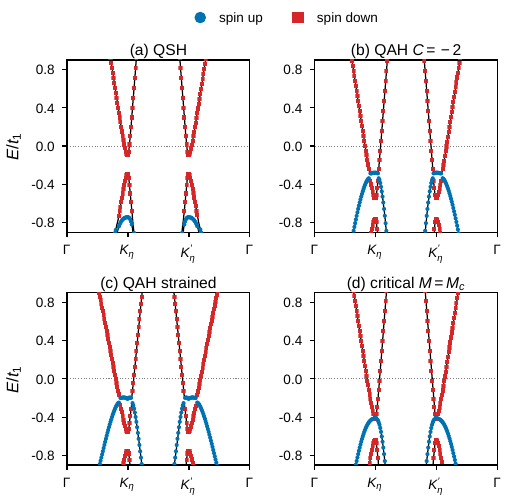}
\caption{Band structures along $\Gamma\to K_\eta\to K'_\eta\to\Gamma$ (spin-resolved: circles up, squares down) for (a) the QSH phase, (b) the QAH phase $C=-2$ at $\eta=1$, (c) the strained QAH phase at $\eta=0.7$, and (d) the critical point $M=M_c$. The strain shifts the Dirac points and scales their masses by $g(\eta)$.}
\label{fig:bands}
\end{figure}

Figure~\ref{fig:bands} shows the spin-resolved band structures along the valley path. In the QSH phase [Fig.~\ref{fig:bands}(a)] the gap hosts helical edge modes; in the QAH phase [Fig.~\ref{fig:bands}(b)] the exchange field inverts one spin sector and the gap contains \emph{two} co-propagating chiral edge branches per edge. Under strain [Fig.~\ref{fig:bands}(c)] the valleys move and the masses shrink by $g(\eta)$, so the transition line $M_c$ moves accordingly.

\begin{figure}[htbp]
\includegraphics[width=\columnwidth]{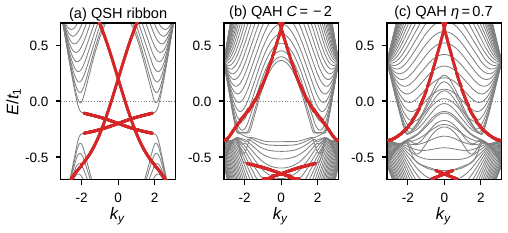}
\caption{Zigzag-ribbon spectra ($N_w=30$ cells) with edge spectral weight highlighted (red): (a) QSH phase with helical edge pairs, (b) QAH phase $C=-2$ with edge-localized branches crossing the gap, (c) strained QAH phase at $\eta=0.7$.}
\label{fig:ribbon}
\end{figure}

Ribbon spectra (Fig.~\ref{fig:ribbon}) confirm the bulk-boundary correspondence: edge-localized branches cross the Fermi level inside the bulk gap---two co-propagating branches per edge in the C\,$=\,\pm2$ phases, as required by the Chern number, and one helical pair per edge in the QSH phase. The chiral edge velocity extracted from the in-gap branches is strain dependent: $|v_{\rm edge}|$ decreases monotonically as the valleys merge (Appendix~\ref{app:velocities}), providing an elastic handle on edge-state transport without gates or magnetic fields.

\section{Berry-curvature redistribution}\label{sec:berry}

\begin{figure}[htbp]
\includegraphics[width=\columnwidth]{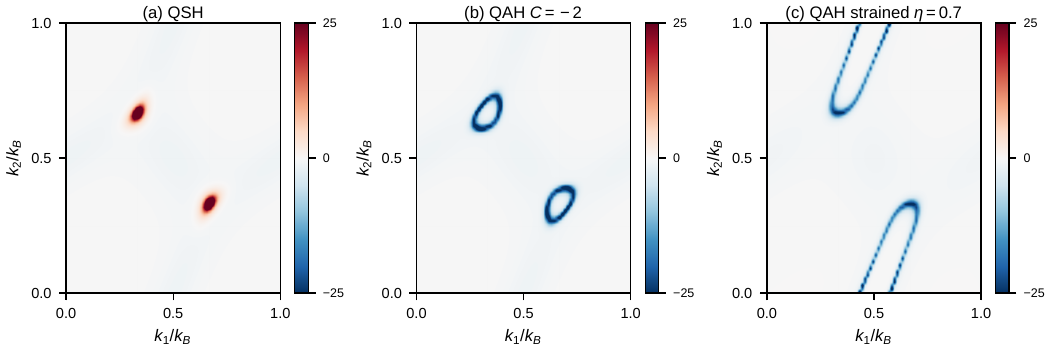}
\caption{Occupied-band Berry curvature $\Omega(\bm{k})$ (in lattice units, plotted in the convention $C=(1/2\pi)\int\Omega\,d^2k$ in which the maps integrate directly to the Chern numbers quoted in the text) for (a) the QSH phase, (b) the QAH phase $C=-2$, and (c) the strained QAH phase $\eta=0.7$. Strain dilutes and relocates the curvature peaks away from the high-symmetry points, tracking the displaced Dirac valleys.}
\label{fig:berry}
\end{figure}

Figure~\ref{fig:berry} maps the occupied-band Berry curvature, computed from the Kubo formula and plotted in the convention $C=(1/2\pi)\int\Omega\,d^2k$, so that each map integrates directly to the Chern number quoted in the text. In the QSH phase [Fig.~\ref{fig:berry}(a)] the curvature is dominated by sharp same-sign peaks at the two valleys, contributed by the small-gap spin sector, sitting on a broad compensating background of opposite sign; the integral vanishes ($C=0$), while the individual spin sectors integrate to $\mp1$. In the QAH phase [Fig.~\ref{fig:berry}(b)] the valley peaks acquire a common sign and integrate to $-2$ for $M>0$. Under strain [Fig.~\ref{fig:berry}(c)] the peaks follow the displaced valleys, $K(\eta)$, and their amplitude scales with $g(\eta)$: strain literally drags the Berry-curvature hotspots across the Brillouin zone, which is the microscopic origin of the $g(\eta)$-scaled phase boundaries.

\section{Disorder robustness}\label{sec:disorder}

\begin{figure}[htbp]
\includegraphics[width=\columnwidth]{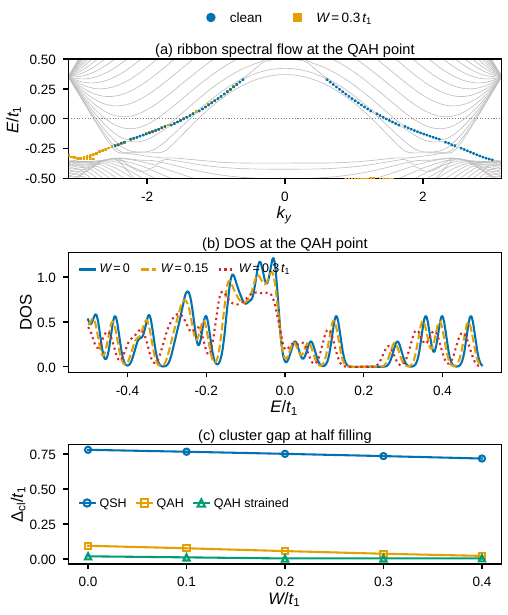}
\caption{Disorder robustness of the strain-tuned QAH phase. (a) Ribbon spectral flow at $W=0$ (circles) and $W=0.3t_1$ Anderson disorder (squares): edge-localized spectral flow survives, while bulk bands smear. (b) Disorder-averaged density of states at the QAH point. (c) Single-particle (many-body-free) cluster gap $\Delta_{\rm cl}$ at half filling versus $W$ for the three representative phases.}
\label{fig:disorder}
\end{figure}

Figure~\ref{fig:disorder} establishes the robustness window. In the disordered ribbon, the edge-localized spectral flow survives up to $W=0.3\,t_1$ while bulk states localize and smear [Fig.~\ref{fig:disorder}(a)], consistent with the general robustness of chiral edge transport in a Chern phase. The disorder-averaged density of states shows the clean bulk gap filling in with disorder, with a partial dip at the chemical potential surviving up to $W=0.3\,t_1$ [Fig.~\ref{fig:disorder}(b)], and the single-particle cluster gap at half filling decays smoothly without closing prematurely [Fig.~\ref{fig:disorder}(c)]. The clean bulk gap at the representative QAH points is set by the Rashba anticrossing of the exchange-induced crossing contour (Sec.~\ref{sec:phase}): at $\lambda_R=0$ the two bands adjacent to the Fermi level cross on that contour, and at finite $\lambda_R$ the anticrossing gap $\Delta_{\rm cont}=2|\langle u_2|H_R|u_3\rangle|$ opens along it. Evaluated explicitly on the contour, the global gap is $\Delta=0.068\,t_1$ at $(M,\eta)=(0.65,1)$ and $\Delta=0.047\,t_1$ at $(0.65,0.7)$---i.e. $3.4\lambda_R$ and $2.3\lambda_R$ (Appendix~\ref{sec:methods}). The robustness window explored here, $W\le0.3\,t_1$, therefore corresponds to $W/\Delta\approx4.5$--$6.5$. The contour gap is nearly strain-independent under compression ($\Delta=0.068$, $0.067$, $0.067\,t_1$ at $\eta=1,1.2,1.4$) and narrows toward the merging strain ($0.047\,t_1$ at $\eta=0.7$); toward the upper edge of the topological window it shrinks further ($\Delta\approx0.009\,t_1\approx0.4\lambda_R$ at $|M|=2.6$, where the contour approaches the vanishing Rashba form factor at $\Gamma$).

\section{Conclusions}\label{sec:conc}

We have shown that uniaxial strain is a quantitative control parameter for magnetic Chern physics on the honeycomb lattice. Strain renormalizes the topological Dirac mass by the analytic factor $g(\eta)$, moves the QSH$\to$QAH boundary along $M_c(\eta)=3\sqrt{3}\lambda_{\rm SO}g(\eta)$, and converts the exchange-driven band crossing---which at $\lambda_R=0$ expands into a gapless band-overlap contour---into a higher-Chern QAH phase $C=\mp2$ at finite Rashba coupling: the gap closes only at the two inversion-related valleys, each closing transferring one quantum of Chern number with the same sign. The boundary is shifted downward by the Rashba coupling by an amount of order $\lambda_R$, and the shift itself scales with $g(\eta)$. At $\eta=1/2$ the Dirac structure annihilates at a quadratic band touching where the $C=0$ (QSH) phase survives with its spin-Chern parity intact. The strain-tuned QAH phase carries two chiral edge channels per edge, tolerates Anderson disorder up to $W\sim0.3\,t_1$---several times its Rashba-induced bulk gap---and offers an elastic handle on both the phase boundary and the edge velocity.

Experimentally, the model maps onto magnetic functionalized graphene\cite{Qiao2010} and onto honeycomb ferromagnets with strong spin--orbit coupling; the required exchange fields ($M\sim0.3$--$0.7\,t_1$), strain levels ($|\eta-1|\sim10\%$), and disorder tolerance are within reach of current substrate-engineering and transfer techniques. Beyond the specific platform, the mechanism---exchange-driven band crossings whose gap closings are pinned to inversion-related valleys and transfer charge in multiples set by the surviving point-group symmetry---is generic and applies to any magnetic Dirac material with strain-tunable hoppings.

\begin{acknowledgments}
This work was supported by institutional resources.
\end{acknowledgments}

\appendix

\section{Full derivation of $K(\eta)$ and $g(\eta)$}\label{app:derivation}

The nearest-neighbor structure factor is
\begin{equation}
f(\bm{k})=t_1\left[e^{ik_x}+2\eta e^{-ik_x/2}\cos\left(\frac{\sqrt{3}k_y}{2}\right)\right],
\end{equation}
where we used $\dds_1=(1,0)$ and $\dds_{2,3}=(-1/2,\pm\sqrt{3}/2)$. Setting $f(\bm{k})=0$ gives
\begin{equation}
e^{3ik_x/2}=-2\eta\cos\left(\frac{\sqrt{3}k_y}{2}\right).
\end{equation}
Since the left-hand side has modulus one, one must have
\begin{equation}
\left|\cos\left(\frac{\sqrt{3}k_y}{2}\right)\right|=\frac{1}{2\eta},
\qquad \eta\ge\frac12.
\end{equation}
The branch $k_x=0$ corresponds to $\cos(\sqrt{3}k_y/2)=-1/(2\eta)$, which yields Eq.~\eqref{eq:Keta}. The other branch,
\begin{equation}
\cos\left(\frac{\sqrt{3}k_y}{2}\right)=+\frac{1}{2\eta},
\qquad k_x=\pm\frac{2\pi}{3},
\end{equation}
is equivalent to Eq.~\eqref{eq:Keta} modulo reciprocal-lattice vectors.

For the NNN vectors we take the cyclic choice
\begin{equation}
\begin{aligned}
\bm{d}_1&=(0,\sqrt{3}),\\
\bm{d}_2&=\left(-\frac{3}{2},-\frac{\sqrt{3}}{2}\right),\qquad
\bm{d}_3=\left(\frac{3}{2},-\frac{\sqrt{3}}{2}\right),
\end{aligned}
\end{equation}
with $\nu_i=-1$. At $\bm{k}=(0,k_y)$ and with $\theta=\sqrt{3}k_y$, the NNN mass function becomes
\begin{equation}
\begin{aligned}
m(0,k_y)
&=-2\nu\left[\sin\theta+\sin\left(-\frac{\theta}{2}\right)
+\sin\left(-\frac{\theta}{2}\right)\right]\\
&=2\sin\theta-4\sin\frac{\theta}{2}.
\end{aligned}
\end{equation}
At the valley, $\cos(\theta/2)=-1/(2\eta)$, so
\begin{equation}
\begin{aligned}
\sin\frac{\theta}{2}
&=\frac{\sqrt{4\eta^2-1}}{2\eta},\\
\sin\theta
&=2\sin\frac{\theta}{2}\cos\frac{\theta}{2}
=-\frac{\sqrt{4\eta^2-1}}{2\eta^2}.
\end{aligned}
\end{equation}
Therefore
\begin{equation}
\begin{aligned}
m(\bm{K}(\eta))
&=2\sin\theta-4\sin\frac{\theta}{2}\\
&=-\frac{\sqrt{4\eta^2-1}}{\eta^2}
-\frac{2\sqrt{4\eta^2-1}}{\eta}\\
&=-\frac{(2\eta+1)\sqrt{4\eta^2-1}}{\eta^2},
\end{aligned}
\end{equation}
with the opposite sign at the time-reversed valley. Hence
\begin{equation}
g(\eta)
=\frac{|m(\bm{K}(\eta))|}{3\sqrt{3}}
=\frac{(2\eta+1)\sqrt{4\eta^2-1}}{3\sqrt{3}\,\eta^2},
\end{equation}
which is Eq.~\eqref{eq:geta}. At $\eta=1$ this reproduces $g(1)=1$, and as $\eta\to1/2^+$ it vanishes as $\sqrt{2\eta-1}$, consistent with the square-root dispersion of the emergent QBT.

For completeness, the strain derivatives are
\begin{equation}
\frac{dK_y}{d\eta}
=-\frac{2}{\sqrt{3}\,\eta\sqrt{4\eta^2-1}}
\end{equation}
for the upper branch of Eq.~\eqref{eq:Keta}, and
\begin{equation}
\frac{dg}{d\eta}
=-\frac{2(2\eta+1)(\eta-1)}
{3\sqrt{3}\,\eta^3\sqrt{4\eta^2-1}}.
\end{equation}
In particular, $g'(1)=0$, and $g(\eta)$ is slowly varying near $\eta=1$, as stated in the main text.

\section{Chiral edge velocities}\label{app:velocities}

The in-gap chiral branches of the strained ribbon were fitted linearly near the Fermi level, $E\approx\pm v_{\rm edge}(k_y-k_0)$. The extracted velocities $v_{\rm edge}(\eta)$ decrease monotonically as $\eta\to1/2$ (e.g., the branch slope at the Fermi level grows monotonically from $\eta=0.6$ to $\eta=1.4$), where the valleys and their edge projections merge.

\section{Numerical methods and verification of the topological assignments}\label{sec:methods}

All Chern numbers are computed with the non-Abelian Fukui--Hatsugai--Suzuki lattice method \cite{Fukui2005} on $N\times N$ meshes spanning the full Brillouin zone; the method is invariant under U(2) gauge rotations of the occupied subspace, so the energy ordering of the two occupied bands (which cross internally at $M\neq0$, $\lambda_R=0$) does not affect the result. Mesh convergence was checked at every quoted assignment: the FHS integers are identical on $18\times18$, $24\times24$, and $30\times30$ meshes wherever the direct gap is open, and the method reproduces the exact known values on the calibration cases (pure Kane--Mele: $C=0$, $C_\uparrow=-1$, $C_\downarrow=+1$; two-copy Haldane: $C=-2$). In the gapless regions ($\lambda_R=0$ beyond $M_c$; the QBT column near $\eta=1/2$; and the narrow stripe where the direct gap falls below the mesh resolution) the FHS values are gauge- and mesh-dependent and are not quoted. The sign convention was calibrated against the two-copy Haldane insulator, whose lattice Chern number is fixed by its construction.

As an independent check, the occupied-band Berry curvature was computed from the Kubo formula and integrated over the Brillouin zone on $120\times120$ grids; in the convention $C=(1/2\pi)\int\Omega\,d^2k$ used for Fig.~\ref{fig:berry} the integrals reproduce the FHS Chern numbers (e.g., $-1.997$ and $-1.984$ on the $80\times80$ maps of Fig.~\ref{fig:berry}(b),(c), converging to $-2.000$ on finer grids). The ribbon edge-state count provides a third, real-space check of the bulk-boundary correspondence.

The location of the QSH$\to$QAH boundary at finite $\lambda_R$ was determined not from the FHS flip (which is mesh-limited near a vanishing gap) but by monitoring the valley direct gap itself, which closes linearly in $|M-M_c^{\rm num}|$ at both valleys simultaneously; this locates $M_c^{\rm num}$ to $\pm0.001$ (values in Eq.~\eqref{eq:Mcnum}). The Rashba-induced downward shift of the boundary is explained by second-order level repulsion at the valleys: at $M=M_c$ the two crossing states (both sublattice-$A$ localized, hence exactly Rashba-decoupled from each other) are degenerate, and the form factors of the Rashba term couple one of them to the opposite-spin valley level $\Delta E\approx0.21\,t_1$ below with matrix element $3\lambda_R$ while leaving the other uncoupled. The coupled state is repelled upward by $(3\lambda_R)^2/\Delta E$, so the closing moves to $M^{\rm num}\simeq M_c-9\lambda_R^2/(2\Delta E)$. Solving the self-consistent condition $2M-(m_\uparrow+m_\downarrow)+9\lambda_R^2/[2M-(m_\uparrow-m_\downarrow)]=0$ reproduces the measured values of Eq.~\eqref{eq:Mcnum} to $\pm0.001\,t_1$ for $\lambda_R\le0.02$ (deviations grow for $\lambda_R\ge0.03$, where the perturbative treatment breaks down). The symmetry statements were verified at the matrix level: $H(-\bm{k})=\tau_x S_z(\pi)H(\bm{k})[\tau_x S_z(\pi)]^\dagger$ holds to machine precision for all parameters, while no vertical mirror symmetry is preserved for $M\neq0$.

The bulk gaps quoted in Sec.~\ref{sec:disorder} were computed on the exchange-induced crossing contour itself rather than on a uniform momentum grid. At $\lambda_R=0$ the two bands adjacent to the Fermi level cross on the contour $E_{\uparrow,-}(\bm{k})=E_{\downarrow,+}(\bm{k})$; we trace it by bisection along 720 rays emanating from a valley --- where the $\lambda_R=0$ direct gap is exactly zero, to $2\times10^{-15}\,t_1$ --- evaluate the Rashba-gapped direct gap on the traced points, and refine the minimum with successive two-dimensional zoom grids (final mesh spacing $2.5\times10^{-5}$ in $\bm{k}$). At every refined minimum the gap coincides with $2|\langle u_2|H_R|u_3\rangle|$ to within $2\times10^{-4}\,t_1$, confirming that it is the Rashba anticrossing of the contour. An independent $300\times300$ full-zone scan reproduces the same global minima ($0.0676$ and $0.0468\,t_1$ at the two representative QAH points). Uniform grids converge to these values only at resolutions $N_k\gtrsim500$ ($0.0987$, $0.0709$, $0.0684$, $0.0677\,t_1$ at $N_k=48$, $120$, $240$, $960$ for $\eta=1$), which is why coarse-grid estimates overestimate the gap; for the $|M|=2.6$ point the contour encircles $\Gamma$ and the global gap is $0.0086\,t_1$.

Finally, the real-space construction was validated against the Bloch Hamiltonian by comparing the $N_1\times N_2$ torus spectrum at zero twist with the union of the Bloch spectra at the folded momenta. The next-nearest-neighbor circulation number is assigned with opposite signs on the two sublattices: the two triangular sublattices are related by a reflection, so equal displacements carry opposite circulation. With this convention the torus spectrum matches the Bloch union to $10^{-14}\,t_1$ at every size and parameter set tested ($N=2$--$6$, including the strained case), and all ribbon, cluster, and disorder results reported in this paper use this construction.

\FloatBarrier

\end{document}